\documentclass[11pt]{article}
\usepackage[a4paper,margin=1in]{geometry}
\usepackage[numbers,square,sort]{natbib}
\usepackage[hyperfootnotes=false]{hyperref}
\usepackage{amsmath,amssymb,amsthm}
\usepackage{tabularx}
\usepackage{booktabs}

\DeclareTextFontCommand{\textsc}{\upshape\scshape}

\theoremstyle{plain}
\newtheorem{theorem}{Theorem}
\newtheorem{lemma}[theorem]{Lemma}
\newtheorem{corollary}[theorem]{Corollary}

\theoremstyle{definition}

\makeatletter
\def\@endtheorem{\endtrivlist}
\makeatother

\newcommand{\problem}[3]{%
\par\addvspace{\smallskipamount}
\begingroup
\setlength{\fboxsep}{4pt}
\noindent\fbox{%
\begin{tabularx}{\dimexpr\linewidth-2\fboxsep-2\fboxrule\relax}{@{}l@{\quad}X@{}}
\multicolumn{2}{@{}l@{}}{\textsc{#1}} \\[0.4ex]
\textbf{Input:} & #2 \\[0.2ex]
\textbf{Question:} & #3
\end{tabularx}%
}\par
\endgroup
\addvspace{\smallskipamount}
}

\newcommand{\edge}[2]{#1#2}
\newcommand{\sol}[1]{\operatorname{Sol}(#1)}
\newcommand{\minsol}[1]{\operatorname{MinSol}(#1)}
\newcommand{\obs}[1]{\operatorname{Obs}(#1)}

\newcommand{\rclass}[2]{#1 \cap #2\text{\normalfont\sffamily -free}}
\newcommand{\Gchordal}{\mathsf{Chordal}}

\newcommand{\D}{\mathcal{D}}
\newcommand{\EM}{E_M}
\newcommand{\G}{\mathcal{G}}
\newcommand{\HH}{\mathcal{H}}
\newcommand{\I}{\mathcal{I}}
\newcommand{\Z}{\mathcal{Z}}

\begin{document}
\title{Transferring polynomial kernels between vertex deletion problems}
\author{Dekel Tsur\thanks{Stein Faculty of Computer and Information Science,
Ben-Gurion University of the Negev.
Email \href{mailto:dekelts@cs.bgu.ac.il}{dekelts@cs.bgu.ac.il}.}}
\date{}
\maketitle

\begin{abstract}
For each graph class $\G$, an instance of \textsc{$\G$ Vertex Deletion}
consists of a graph $G$ and a nonnegative integer $k$.
The question is whether $G$ has a set of at most $k$ vertices whose deletion
leaves a graph in $\G$.
Let $\G$ be hereditary, and let $\G'$ be a nontrivial subclass obtained
by forbidding a fixed finite family of graphs as induced subgraphs.
Under additional assumptions, we give two methods for obtaining a polynomial
kernel for \textsc{$\G'$ Vertex Deletion} from one for
\textsc{$\G$ Vertex Deletion}.
The first method treats the original kernel as a black box.
The second adapts the reduction rules of the original kernel.
Applying the second method to the \textsc{Chordal Vertex Deletion} kernel of
\citet{agrawal2019feedback} gives a kernel with $O(k^{24} \log^{12} k)$
vertices for \textsc{Strictly Chordal Vertex Deletion} and a kernel with
$O(k^{35} \log^{8} k)$ vertices for \textsc{4-Leaf Power Vertex Deletion}.
\end{abstract}

\section{Introduction}
Let $\G$ be a class of graphs.
Given a graph $G$ and a nonnegative integer $k$, \textsc{$\G$ Vertex Deletion}
asks whether deleting at most $k$ vertices from $G$ yields a graph in $\G$.
A graph class is \emph{hereditary} if it is closed under taking induced subgraphs,
and \emph{nontrivial} if it contains infinitely many graphs and excludes infinitely many.
\citet{lewis1980node} showed that \textsc{$\G$ Vertex Deletion} is NP-hard
when $\G$ is hereditary and nontrivial.
A central question in parameterized complexity is which classes $\G$ admit
a polynomial kernel for \textsc{$\G$ Vertex Deletion} with parameter $k$.
If $\G$ is finite, we can decide the problem in polynomial time by
enumerating the possible vertex sets of the remaining graph, all of bounded size.
This gives a constant-size kernel.

Polynomial kernels are also known when $\G$ is the class of
edgeless graphs \citep{buss1993nondeterminism,chen2001vertex,lampis2011kernel},
forests \citep{burrage2006undirected,thomasse2010kernel,iwata2017linear},
bipartite graphs \citep{kratsch2014compression,koana2026deterministic},
chordal graphs \citep{jansen2018approximation,agrawal2019feedback},
or interval graphs \citep{agrawal2023polynomial}.
For some nonhereditary classes $\G$, the problem is fixed-parameter tractable
but admits no polynomial kernel unless $\mathrm{NP} \subseteq \mathrm{coNP/poly}$.
For each fixed $s \geq 2$, \citet[Corollary~5]{hartung2015parameterized}
proved this lower bound for deletion to the class of graphs in which every
connected component has diameter at most $s$.
\citet[Theorem~10]{bentert2024breaking} proved it for deletion to the class
of graphs in which every connected component has a universal vertex.

A hereditary graph class $\G$ is characterized by its family $\obs{\G}$ of
minimal forbidden induced subgraphs.
For a family $\HH$ of graphs, a graph is \emph{$\HH$-free} if it contains no induced
subgraph isomorphic to a member of $\HH$.
Thus, $\G$ is the class of $\obs{\G}$-free graphs.
We write $\rclass{\G}{\HH}$ for the class of $\HH$-free graphs in $\G$.
If $\obs{\G}$ is finite and each of its members has at most $d$ vertices,
the \textsc{$d$-Hitting Set} kernel of \citet{fafianie2015shortcut} yields a kernel
with $O(k^d)$ vertices for \textsc{$\G$ Vertex Deletion}.
In this paper, we consider the following question.
Suppose that $\G$ is hereditary, $\obs{\G}$ is infinite, and
\textsc{$\G$ Vertex Deletion} has a polynomial kernel.
Let $\HH$ be a fixed nonempty finite family of graphs such that
$\rclass{\G}{\HH}$ is nontrivial.
Does \textsc{$\rclass{\G}{\HH}$ Vertex Deletion} have a polynomial kernel?
Many graph classes can be expressed in this way.
For example, the class of block graphs is equal to
$\rclass{\Gchordal}{\{\textrm{diamond}\}}$,
and the class of strictly chordal graphs is equal to
$\rclass{\Gchordal}{\{\textrm{dart},\textrm{gem}\}}$
\citep{golumbic2002block}.

In Section~\ref{sec:black-box}, we give a black-box method for obtaining
polynomial kernels for such problems.
Theorem~\ref{thm:black-box} answers the question affirmatively whenever
$\G$ is recognizable in polynomial time and satisfies the structural condition
of Lemma~\ref{lem:pre-reduction}.
In particular, the condition holds if $\G$ contains all edgeless graphs and
is closed under one-vertex sums.
Let $d$ be the maximum number of vertices in a graph in $\HH$.
The deletion set must hit every induced copy of a graph in $\HH$.
We use the \textsc{$d$-Hitting Set} kernel to reduce the number of such
constraints to $O(k^d)$.
We then encode these constraints in the graph and apply the kernel for
\textsc{$\G$ Vertex Deletion} with parameter $O(k^d)$.
To the best of our knowledge, this gives the first polynomial kernels
for vertex deletion to
4-leaf powers, chordal $(p,q)$-graphs for fixed $p \geq 2$ and $q \geq 1$,
strictly chordal graphs, bipartite distance-hereditary graphs, and line
graphs of forests (Table~\ref{tab:black-box}).
The result for \textsc{4-Leaf Power Vertex Deletion} resolves an open
problem posed by \citet{ahn2023polynomial}.

In Section~\ref{sec:general}, we give a second method that adapts the
reduction rules of the kernel for \textsc{$\G$ Vertex Deletion} to handle
the hitting set constraints directly.
In Section~\ref{sec:chordal}, we apply this method to the
\textsc{Chordal Vertex Deletion} kernel of \citet{agrawal2019feedback}.
Table~\ref{tab:adapted} shows how the resulting kernel for
\textsc{$\rclass{\Gchordal}{\HH}$ Vertex Deletion} (Theorem~\ref{thm:main})
improves the bounds for the first three classes in Table~\ref{tab:black-box}.
In particular, we obtain a kernel with $O(k^{24} \log^{12} k)$ vertices for
\textsc{Strictly Chordal Vertex Deletion} and a kernel with
$O(k^{35} \log^8 k)$ vertices for \textsc{4-Leaf Power Vertex Deletion}.

\section{Preliminaries}

All graphs are finite, simple, and undirected.
We use binary logarithms and take $\log x = \log_2 \max\{2,x\}$ in
asymptotic bounds.
Two instances are \emph{equivalent} if they have the same answer.
A reduction rule is \emph{safe} if it produces an equivalent instance.
A \emph{polynomial kernel} is a polynomial-time algorithm that maps an
instance with parameter $k$ to an equivalent instance of the same problem
whose encoding length and parameter are polynomially bounded in $k$.

Let $G$ be a graph.
We denote the vertex set and edge set of $G$ by $V(G)$ and $E(G)$, respectively.
An edge with endpoints $u$ and $v$ is denoted $\edge{u}{v}$.
For a vertex $v \in V(G)$, $N_G(v)$ is the set of neighbors of $v$.
For a set of vertices $X \subseteq V(G)$, $G[X]$ is the subgraph of $G$ induced by $X$,
and $G-X = G[V(G) \setminus X]$.
A \emph{clique} in $G$ is a set of vertices in which any two distinct vertices
are adjacent.
An \emph{independent set} in $G$ is a set of pairwise nonadjacent vertices.

\subsection{Graph classes}

A graph is a \emph{$(p,q)$-graph} if its vertices can be partitioned into
$p$ independent sets and $q$ cliques, allowing empty parts.
The graph $(q+1)K_{p+1}$ consists of $q+1$ disjoint copies of $K_{p+1}$.

A graph $G$ is \emph{distance-hereditary} (DH) if, for every connected
induced subgraph $F$ of $G$, the distance between any two vertices of $F$
is the same in $F$ as in $G$.

A \emph{block} of a graph is a maximal connected subgraph with no cut vertex.
A graph is a \emph{block graph} if each of its blocks is a clique.

A \emph{hole} is a cycle graph on at least four vertices.
A graph is \emph{chordal} if it contains no hole as an induced subgraph.

A set $S \subseteq V(G)$ is a \emph{minimal vertex separator} if, for some
$u,v \in V(G) \setminus S$, it is inclusion-minimal among the sets
separating $u$ from $v$ in $G$.
A graph is \emph{strictly chordal} if it is chordal and its distinct minimal
vertex separators are pairwise disjoint.
A graph is \emph{Ptolemaic} if it is chordal and distance-hereditary.


For an integer $\ell \geq 2$, a graph $G$ with at least two vertices is an
\emph{$\ell$-leaf power} if there is a tree $T$ and a bijection
$f$ from $V(G)$ to the leaves of $T$ such that, for any two distinct vertices
$u,v \in V(G)$, we have $\edge{u}{v} \in E(G)$ if and only if the distance
between $f(u)$ and $f(v)$ in $T$ is at most $\ell$.
We also regard graphs with at most one vertex as $\ell$-leaf powers.

\begin{lemma}\label{lem:4-leaf-power}
There is a finite family $\HH^*$ of graphs on at most nine vertices each such
that a graph is a 4-leaf power if and only if it is chordal and $\HH^*$-free.
\end{lemma}

\begin{proof}
The characterization follows from \citet[Corollary~3.1]{dom2008closest}.
It remains to establish the bound on the order of the forbidden graphs.
We may take $\HH^*$ to be the family of chordal minimal forbidden induced
subgraphs for 4-leaf powers.
In their proof, the authors start with one of the eight graphs in their
Figure~2 and add at most one vertex for each
pair of vertices with equal closed neighborhoods.
The added vertex is adjacent to exactly one vertex of the pair.
For each of the eight graphs, its order plus the number of such pairs is
at most nine, which gives the claimed bound.
\end{proof}

\subsection{Structural properties of chordal graphs}

A \emph{perfect elimination order} of an undirected graph $G$ is an ordering
$v_1,\ldots,v_n$ of its vertices such that
$N_G(v_i) \cap \{v_j \colon j > i\}$ is a clique for every $i$.

\begin{theorem}[\citet{fulkerson1965incidence}]\label{thm:chordal}
A graph $G$ is chordal if and only if $G$ has a perfect elimination order.
\end{theorem}

\begin{corollary}\label{cor:chordal-edges}
If $G$ is chordal with clique number $\kappa$, then $|E(G)| \leq (\kappa-1) |V(G)|$.
\end{corollary}
\begin{proof}
By Theorem~\ref{thm:chordal}, $G$ has a perfect elimination order.
The later neighbors of each vertex form a clique together with that vertex,
so each vertex has at most $\kappa-1$ later neighbors.
The claim follows by counting each edge at its earlier endpoint.
\end{proof}

A \emph{clique forest} of a graph $G$ is a forest on the maximal cliques of
$G$ in which, for each $v \in V(G)$, the cliques containing $v$ induce a subtree.
The nodes of the forest are called \emph{bags}.

\begin{theorem}[{\citet{gavril1974intersection}}]
\label{thm:clique-forest}
A graph $G$ is chordal if and only if it has a clique forest.
\end{theorem}

\subsection{Hitting sets}

Let $\D$ be a family of sets.
A set $S$ is a \emph{hitting set} for $\D$ if $S \cap D \neq \emptyset$
for every $D \in \D$.
For fixed $d$, \textsc{$d$-Hitting Set} asks whether a family $\D$ of sets of
size at most $d$ has a hitting set of size at most a given nonnegative integer $k$.

\begin{theorem}[{\citet[Section~8 of the full version]{fafianie2015shortcut}}]
\label{thm:hitting-set}
Fix a positive integer $d$.
There is a polynomial-time algorithm that, given an instance $(\D,k)$
of \textsc{$d$-Hitting Set}, computes a subfamily $\D' \subseteq \D$
with the following properties.
\begin{enumerate}
\item
$|\D'| \leq (k+1)^d$.
\item
For every set $S$ of size at most $k$, $S$ is a hitting set for $\D$
if and only if $S$ is a hitting set for $\D'$.
\end{enumerate}
\end{theorem}

\section{Black-box method}\label{sec:black-box}

Let $\G$ be a polynomial-time recognizable hereditary graph class for which
\textsc{$\G$ Vertex Deletion} has a polynomial kernel.
Let $\HH$ be a fixed nonempty finite family of graphs such that
$\rclass{\G}{\HH}$ is nontrivial.
Under the additional condition on $\G$ in Lemma~\ref{lem:pre-reduction},
we show how to use this kernel to obtain one for
\textsc{$\rclass{\G}{\HH}$ Vertex Deletion}.

For each fixed integer $d \geq 2$, we define the following problem.
\problem{$d$-Constrained $\G$ Vertex Deletion}
{An undirected graph $G$, a nonnegative integer $k$, and a family $\Z$ of
subsets of $V(G)$ such that $2 \leq |X| \leq d$ for every $X \in \Z$.}
{Is there a set $S \subseteq V(G)$ such that $|S| \leq k$, $G-S \in \G$,
and $S$ is a hitting set for $\Z$?}

Let $d$ be the maximum number of vertices in a graph in $\HH$.
Since $\rclass{\G}{\HH}$ is nontrivial, every graph in $\HH$ has at least
two vertices.

Given an instance $(G,k)$ of \textsc{$\rclass{\G}{\HH}$ Vertex Deletion},
our kernelization algorithm proceeds in five steps.
\begin{enumerate}
\item
Let $\Z_0$ be the family of all $X \subseteq V(G)$ for which $G[X]$ is
isomorphic to a member of $\HH$.
The instance $(G,k,\Z_0)$ of \textsc{$d$-Constrained $\G$ Vertex Deletion}
is equivalent to $(G,k)$.

\item
Apply Theorem~\ref{thm:hitting-set} to $(\Z_0,k)$ to obtain a subfamily
$\Z \subseteq \Z_0$ of size $O(k^d)$.
The resulting instance $(G,k,\Z)$ is equivalent to $(G,k,\Z_0)$.

\item\label{step:pre-reduction}
Apply the reduction of Lemma~\ref{lem:pre-reduction} to $(G,k,\Z)$ to obtain
an equivalent instance $(G',k')$ of \textsc{$\G$ Vertex Deletion}.

\item
Apply a kernelization algorithm for \textsc{$\G$ Vertex Deletion}
to $(G',k')$ to obtain an equivalent instance $(G'',k'')$.

\item\label{step:black-box-output}
Apply the reduction of Lemma~\ref{lem:reduction} to $(G'',k'',\emptyset)$
to obtain an equivalent instance $(G^*,k^*)$ of
\textsc{$\rclass{\G}{\HH}$ Vertex Deletion}.
Return $(G^*,k^*)$.
\end{enumerate}

The idea behind the first two steps has been used in previous
kernelization algorithms, for example, in the kernel for
\textsc{Proper Interval Vertex Deletion} of
\citet[Lemmas~3.2 and~4.1]{fomin2013polynomial}.

\begin{lemma}
The instance $(G^*,k^*)$ returned by the algorithm above is equivalent
to the input instance $(G,k)$.
\end{lemma}
\begin{proof}
By the definition of the class $\rclass{\G}{\HH}$,
the instance $(G,k)$ of \textsc{$\rclass{\G}{\HH}$ Vertex Deletion} is equivalent to
the instance $(G,k,\Z_0)$ of \textsc{$d$-Constrained $\G$ Vertex Deletion}.
By Theorem~\ref{thm:hitting-set}, $(G,k,\Z_0)$ and $(G,k,\Z)$ have the same
solutions.
The remaining steps preserve equivalence by Lemma~\ref{lem:pre-reduction},
the correctness of the kernel for \textsc{$\G$ Vertex Deletion}, and
Lemma~\ref{lem:reduction}, respectively.
\end{proof}

The next lemma gives the reduction for step~\ref{step:pre-reduction}.
A \emph{one-vertex sum} of two graphs is obtained by taking their disjoint
union and identifying one vertex of the first graph with one vertex of the second.
\begin{lemma}\label{lem:pre-reduction}
Let $d \geq 2$ be a fixed integer.
Let $\G$ be a nontrivial hereditary graph class.
Suppose that a graph $H \notin \G$ has an edge $\edge{a}{b}$ with the
following property.
For every $H' \in \G$ and every $v \in V(H')$, the one-vertex sum of
$H-\{a\}$ and $H'$ that identifies $b$ with $v$ belongs to $\G$, as does
the one-vertex sum of $H-\{b\}$ and $H'$ that identifies $a$ with $v$.
Then there is a polynomial-time reduction from
\textsc{$d$-Constrained $\G$ Vertex Deletion} to \textsc{$\G$ Vertex Deletion}.
On input $(G,k,\Z)$, the reduction outputs an instance whose graph has
$O(|V(G)|+|\Z|)$ vertices and $O(|E(G)|+|\Z|)$ edges.
The output parameter is $k + \sum_{X \in \Z} (|X|-1)$.
\end{lemma}
\begin{proof}
We first show that for every $G \in \G$, adding an isolated vertex or
taking the disjoint union with $H-\{a,b\}$ preserves membership in $\G$.
If $H = K_2$, then $\G$ consists of all edgeless graphs since it is
infinite and hereditary, so both claims hold.
Suppose now that $H-\{a,b\}$ is nonempty.
It suffices to prove the second claim, since the first then follows by heredity.
If $V(G) = \emptyset$, the second claim follows by taking $H' = K_1$ in the
hypothesis and deleting $b$ from $H-\{a\}$.
Otherwise, let $G_1$ be the one-vertex sum of $G$ and $H-\{a\}$
that identifies $b$ with any vertex of $G$.
Let $G_2$ be the one-vertex sum of $G_1$ and a fresh copy of $H-\{a\}$
that identifies $b$ with any vertex of $V(G_1) \setminus V(G)$.
By hypothesis, $G_1,G_2 \in \G$.
Deleting $V(G_1) \setminus V(G)$ from $G_2$ yields the disjoint union
of $G$ and $H-\{a,b\}$, which belongs to $\G$ by heredity.

The desired reduction is the composition of the following two reductions.
\begin{enumerate}
\item
A reduction from \textsc{$d$-Constrained $\G$ Vertex Deletion} to
\textsc{$2$-Constrained $\G$ Vertex Deletion}.
\item
A reduction from \textsc{$2$-Constrained $\G$ Vertex Deletion} to
\textsc{$\G$ Vertex Deletion}.
\end{enumerate}

The first reduction is similar to the reduction from
\textsc{Hitting Set} to \textsc{Vertex Cover} in the proof of
\citet[Theorem~20]{jacob2020oblivion}.
The second reduction generalizes the triangle construction
used in the proof of \citet[Theorem~21]{jacob2020oblivion}.

The first reduction is as follows.
Let $(G,k,\Z)$ be an instance of \textsc{$d$-Constrained $\G$ Vertex Deletion}.
Start with $G' = G$ and $\Z' = \emptyset$.
For each $X \in \Z$, fix an ordering $v_1,\ldots,v_p$ of its vertices,
add isolated vertices $u_{X,1},\ldots,u_{X,p}$ to $G'$,
and let $U_X = \{u_{X,1},\ldots,u_{X,p}\}$.
Add to $\Z'$ the pairs $\{v_i,u_{X,i}\}$ for $1 \leq i \leq p$
and $\{u_{X,i},u_{X,j}\}$ for $1 \leq i < j \leq p$.
Finally, return $(G',k',\Z')$, where $k' = k + \sum_{X \in \Z} (|X|-1)$.

To prove that $(G,k,\Z)$ is equivalent to $(G',k',\Z')$,
suppose that $S$ is a solution of $(G,k,\Z)$.
Start with $S' = S$.
For every $X = \{v_1,\ldots,v_p\} \in \Z$, choose $v_i \in S \cap X$
and add $U_X \setminus \{u_{X,i}\}$ to $S'$.
Such a choice is possible since $S$ hits every set in $\Z$.
The graph $G'-S'$ is obtained from $G-S$ by adding one isolated vertex
for each $X \in \Z$, so $G'-S' \in \G$.
Since $|S| \leq k$, we have $|S'| \leq k'$.
Moreover, $S'$ hits every pair in $\Z'$.
Therefore, $S'$ is a solution of $(G',k',\Z')$.

For the opposite direction, suppose that $S'$ is a solution of $(G',k',\Z')$.
For every $X = \{v_1,\ldots,v_p\} \in \Z$, $S'$ contains at least $|X|-1$
vertices of $U_X$ since every pair of vertices in $U_X$ belongs to $\Z'$.
If $U_X \subseteq S'$, replace $u_{X,1}$ in $S'$ by $v_1$.
This does not increase $|S'|$, and every pair containing $u_{X,1}$
is still hit by its other vertex.
The only changes to $G'-S'$ are the addition of the isolated vertex
$u_{X,1}$ and possibly the deletion of $v_1$, so $G'-S'$ remains in $\G$.
After all such replacements, $|S' \cap U_X| = |X|-1$ for every $X \in \Z$.
Let $S = S' \cap V(G)$.
Then $G-S \in \G$ by heredity and
$|S| = |S'| - \sum_{X \in \Z} (|X|-1) \leq k$.
For each $X \in \Z$, let $u_{X,i}$ be the unique vertex of $U_X \setminus S'$.
Since $S'$ hits $\{v_i,u_{X,i}\}$, we have $v_i \in S \cap X$.
It follows that $S$ is a solution of $(G,k,\Z)$.

The second reduction is as follows.
Let $(G,k,\Z)$ be an instance of \textsc{$2$-Constrained $\G$ Vertex Deletion}.
Start with $G' = G$.
For every $\{u,v\} \in \Z$, add a copy of $H$ to $G'$ by identifying
$a$ with $u$ and $b$ with $v$ and using new vertices for the rest of the copy.
In particular, add the edge $\edge{u}{v}$ if it is absent.
Return $(G',k)$.

To prove that $(G,k,\Z)$ is equivalent to $(G',k)$,
let $S$ be a solution of $(G,k,\Z)$.
Since $S$ hits every pair in $\Z$, the graph $G'-S$ is obtained from $G-S$
by a sequence of one-vertex sums with $H-\{a\}$ at $b$ or $H-\{b\}$ at $a$
and disjoint unions with $H-\{a,b\}$.
Thus, $G'-S \in \G$ and $S$ is a solution of $(G',k)$.

For the opposite direction, let $S'$ be a solution of $(G',k)$.
Each added copy of $H$ is induced in $G'$, so $S'$ meets every copy.
Form $S$ from $S'$ by replacing each new vertex in $S'$ by the vertex
identified with $a$ in its copy of $H$.
Then $S \subseteq V(G)$, $|S| \leq |S'| \leq k$, and $S$ hits every pair in $\Z$.
Every edge added between vertices of $G$ has an endpoint in $S$.
Since $S$ also contains $S' \cap V(G)$, the graph $G-S$ is an induced
subgraph of $G'-S'$ and hence belongs to $\G$.
Thus, $S$ is a solution of $(G,k,\Z)$.

Since $d$ is fixed, the first reduction adds $O(|\Z|)$ vertices and produces
$O(|\Z|)$ pairs.
Since $H$ is fixed, the second reduction adds $O(1)$ vertices and $O(1)$
edges per pair.
This gives the claimed bounds.
\end{proof}

\begin{lemma}
The condition of Lemma~\ref{lem:pre-reduction} holds for
forests,
bipartite graphs,
block graphs,
distance-hereditary graphs,
chordal graphs,
Ptolemaic graphs,
outerplanar graphs,
series-parallel graphs,
pseudoforests, and
almost $r$-forests for every integer $r \geq 0$.
\end{lemma}
\begin{proof}
The first eight classes are closed under one-vertex sums.
For each of these classes, choose a minimal forbidden induced subgraph $H$.
Since the class contains all edgeless graphs, $H$ has at least one edge.
Choose any edge $\edge{a}{b}$ of $H$.
Both $H-\{a\}$ and $H-\{b\}$ belong to the class by minimality, so closure
under one-vertex sums gives the required property.

For pseudoforests, take $H$ to be the diamond and let $a$ and $b$ be its
two vertices of degree three.
A pseudoforest has at most one cycle per connected component, whereas
the two triangles of $H$ lie in the same component.
For almost $r$-forests, let $H$ consist of $r+1$ triangles that share
the edge $\edge{a}{b}$ and have distinct third vertices.
An almost $r$-forest can be made acyclic by deleting at most $r$ edges,
whereas $H$ requires $|E(H)| - |V(H)| + 1 = r+1$ edge deletions.
In both cases, deleting $a$ or $b$ from $H$ yields a star centered at the
other endpoint.
Attaching such a star amounts to adding leaves, which preserves membership
in both classes.
\end{proof}

Since $\G$ is recognizable in polynomial time,
\textsc{$\G$ Vertex Deletion} belongs to NP.
The target class $\rclass{\G}{\HH}$ is hereditary and nontrivial, so its
vertex deletion problem is NP-hard by \citet{lewis1980node}.
Thus, a polynomial-time reduction exists for step~\ref{step:black-box-output}.
The next lemma gives an explicit bound on the number of output vertices.
We give a reduction from the more general problem of
\textsc{$d$-Constrained $\G$ Vertex Deletion} since we will need this
generality in Section~\ref{sec:general}.

\begin{lemma}\label{lem:reduction}
Let $\G$ and $\G'$ be nontrivial hereditary graph classes, and fix an
integer $d \geq 2$.
Suppose that a standard word RAM with $O(\log n)$-bit words recognizes $\G$
in time $T(n,m)$ on graphs with at most $n$ vertices and at most $m$ edges,
where $T(n,m) \geq n+m$ is polynomial.
Then there is a polynomial-time reduction from
\textsc{$d$-Constrained $\G$ Vertex Deletion} to \textsc{$\G'$ Vertex Deletion}.
On input $(G,k,\Z)$, where $G$ has $n$ vertices and $m$ edges,
the reduction outputs an instance whose graph has
$O((T(n,m)+|\Z|) \log^2 n)$ vertices.
\end{lemma}
\begin{proof}
We compose the following four reductions.
\begin{enumerate}
\item
A reduction from \textsc{$d$-Constrained $\G$ Vertex Deletion} to
\textsc{Circuit-SAT}.
\item
A reduction from \textsc{Circuit-SAT} to 3-SAT.
\item
A reduction from 3-SAT to \textsc{Subcubic Vertex Cover}.
\item
A reduction from \textsc{Subcubic Vertex Cover} to
\textsc{$\G'$ Vertex Deletion}.
\end{enumerate}

For the first reduction, let $(G,k,\Z)$ be the input and write
$V(G) = \{1,\ldots,n\}$, capping $k$ at $n$ if necessary.
Let $R$ be a deterministic RAM program that takes $(G,k,\Z)$ as input
and a bit vector $x = (x_1,\ldots,x_n) \in \{0,1\}^n$ as a witness.
It sets $S = \{i \colon x_i = 1\}$
and accepts exactly when $|S| \leq k$, $G-S \in \G$, and $S$ hits every set in $\Z$.
Constructing $G-S$ takes $O(n+m)$ time, and checking the constraints
takes $O(|\Z|)$ time since $d$ is fixed.
Thus, $R$ runs in $O(T(n,m)+|\Z|)$ time.

Since $|\Z| = O(n^d)$ and $T$ is polynomial, $R$ uses polynomial space.
The transition function of the fixed program operates on $O(\log n)$-bit
words and can be implemented with $O(\log^2 n)$ Boolean gates.
With $(G,k,\Z)$ fixed, the reduction of \citet{ben2013fast} therefore
gives a Boolean circuit with
$O((T(n,m)+|\Z|) \log^2 n)$ gates of fan-in at most two.
The circuit is satisfiable if and only if $R$ accepts some $x$, which is
equivalent to $(G,k,\Z)$ being a yes-instance.

For a circuit with $g$ gates of fan-in at most two, the standard gate-by-gate
reduction to 3-SAT produces a 3-CNF formula with $O(g)$ clauses.
The reduction of \citet{garey1974some} from 3-SAT to
\textsc{Subcubic Vertex Cover} produces a graph with $O(g)$ vertices.
Finally, the reductions of \citet[Sections~2 and~3]{komusiewicz2018tight} map
an $r$-vertex instance of \textsc{Subcubic Vertex Cover} to an equivalent
instance of \textsc{$\G'$ Vertex Deletion} with $O(r)$ vertices.
\end{proof}

We obtain the following theorem.

\begin{theorem}\label{thm:black-box}
Let $\G$ be a nontrivial hereditary graph class satisfying the following
conditions.
\begin{enumerate}
\item
There is a polynomial kernel for \textsc{$\G$ Vertex Deletion} with
at most $N(k)$ vertices and $M(k)$ edges.
\item
A standard word RAM with $O(\log n)$-bit words recognizes $\G$
in time $T(n,m)$ on graphs with at most $n$ vertices and at most $m$ edges,
where $T(n,m) \geq n+m$ is polynomial.
\item
$\G$ satisfies the condition of Lemma~\ref{lem:pre-reduction}.
\end{enumerate}
Let $\HH$ be a fixed nonempty finite family of graphs on at most $d$ vertices each,
where $d \geq 2$, such that $\rclass{\G}{\HH}$ is nontrivial.
Then \textsc{$\rclass{\G}{\HH}$ Vertex Deletion} has a polynomial kernel with
$O(T(N(k'),M(k')) \log^2 k)$ vertices, where $k' = O(k^d)$.
\end{theorem}
\begin{proof}
Apply the five steps above.
By Theorem~\ref{thm:hitting-set}, $|\Z| = O(k^d)$.
Thus, by Lemma~\ref{lem:pre-reduction}, the parameter after
step~\ref{step:pre-reduction} satisfies
\[
k' = k + \sum_{X \in \Z} (|X|-1) \leq k + (d-1)|\Z| = O(k^d).
\]
The fourth step yields a graph with at most $N(k')$ vertices and $M(k')$ edges.
Since the kernel has polynomial size, $\log (|V(G'')|) = O(\log k)$.
Applying Lemma~\ref{lem:reduction} with the empty constraint family gives
the claimed bound.
We may cap $k^*$ at $|V(G^*)|$, so the entire instance has size polynomial in $k$.
\end{proof}

Table~\ref{tab:black-box} lists five applications of Theorem~\ref{thm:black-box}.
For each class, we know of no previous polynomial kernel for vertex deletion
on unrestricted input graphs.
For the first three classes, Theorem~\ref{thm:main} below gives smaller kernels.

\begin{table}[htbp]
\centering
\small
\setlength{\belowcaptionskip}{5pt}
\caption{Kernels for \textsc{$\G'$ Vertex Deletion} from
Theorem~\ref{thm:black-box}, where $\G' = \rclass{\G}{\HH}$.
Every base class $\G$ can be recognized in linear time.
We choose the vertex and edge bounds for the base kernels so that $N(k) \leq M(k)$.
The last column gives the resulting vertex bound.
We omit $O(\cdot)$ and write $L = \log k$.
For fixed $p \geq 2$ and $q \geq 1$, we set $s = (p+1)(q+1)$.}
\label{tab:black-box}
\setlength{\tabcolsep}{3pt}
\renewcommand{\arraystretch}{1.08}
\begin{tabular*}{\linewidth}{@{\extracolsep{\fill}}llccc@{}}
\toprule
Class $\G'$ & $\rclass{\G}{\HH}$ & $d$ & $M(k)$ & Vertices \\
\midrule
4-leaf powers & $\rclass{\Gchordal}{\HH^*}$ & $9$
  & $k^{18} L^{14}$ & $k^{162} L^{16}$ \\
  & {\footnotesize\citet{dom2008closest}} & &
  {\footnotesize\citet{agrawal2019feedback}} & \\
\addlinespace
Chordal $(p,q)$-graphs & $\rclass{\Gchordal}{\{(q+1)K_{p+1}\}}$ & $s$
  & $k^{18} L^{14}$ & $k^{18s} L^{16}$ \\
  & {\footnotesize\citet{hell2004partitioning}} & &
  {\footnotesize\citet{agrawal2019feedback}} & \\
\addlinespace
Strictly chordal graphs & $\rclass{\mathsf{Ptolemaic}}{\{\text{dart}\}}$ & $5$
  & $k^{10}$ & $k^{50} L^2$ \\
  & {\footnotesize\citet{golumbic2002block}} & &
  {\footnotesize\citet{tsur2026ptolemaic}} & \\
\addlinespace
Bipartite DH graphs & $\rclass{\mathsf{DH}}{\{K_3\}}$ & $3$
  & $k^{40} L^{30}$ & $k^{120} L^{32}$ \\
  & {\footnotesize\citet{bandelt1986distance}} & &
  {\footnotesize\citet{kim2021polynomial}} & \\
\addlinespace
Line graphs of forests & $\rclass{\mathsf{Block}}{\{K_{1,3}\}}$ & $4$
  & $k^6$ & $k^{24} L^2$ \\
  & {\footnotesize\citet{harary1969graph}} & &
  {\footnotesize\citet{Tsur_kernels}} & \\
\bottomrule
\end{tabular*}
\end{table}

For chordal graphs, the kernel of \citet{agrawal2019feedback} has
$N(k) = O(k^{12} \log^{10} k)$ vertices.
Deleting the modulator $\tilde{D}$ and the vertices added by Rule~7 in the
second pass removes $O(k^3)$ vertices and leaves a chordal graph with
clique number $O(k^6 \log^4 k)$ (see Section~\ref{sec:chordal}).
By Corollary~\ref{cor:chordal-edges}, this graph has $O(N(k) k^6 \log^4 k)$ edges.
Including the edges incident with the deleted vertices gives
\[
M(k) = O(N(k)(k^3 + k^6 \log^4 k)) = O(k^{18} \log^{14} k).
\]
For Ptolemaic graphs, DH graphs, and block graphs, we use $M(k) = O(N(k)^2)$
with vertex bounds $O(k^5)$, $O(k^{20} \log^{15} k)$, and $O(k^3)$, respectively.
The DH bound uses the improvement described by \citet[Section~9]{kim2021polynomial}.

Since $N(k') \leq M(k')$, we have $T(N(k'),M(k')) = O(M(k'))$ in every
row of Table~\ref{tab:black-box}.
If $M(k) = O(k^a \log^b k)$, substituting $k' = O(k^d)$ in
Theorem~\ref{thm:black-box} gives a kernel with $O(k^{ad} \log^{b+2} k)$ vertices.

\section{Adapting reduction rules to handle hitting set constraints}
\label{sec:general}

Let $\G$ be a nontrivial hereditary graph class recognizable in polynomial
time, and let $\HH$ be a fixed nonempty finite family of graphs on at most
$d$ vertices each, where $d \geq 2$.
Assume that $\rclass{\G}{\HH}$ is nontrivial.
This method does not require the structural condition of
Lemma~\ref{lem:pre-reduction}.
It uses a kernel for \textsc{$d$-Constrained $\G$ Vertex Deletion} to
process the constraints directly.
Given an instance $(G,k)$ of \textsc{$\rclass{\G}{\HH}$ Vertex Deletion},
we proceed in four steps.
\begin{enumerate}
\item
Let $\Z_0$ be the family of all $X \subseteq V(G)$ for which $G[X]$ is
isomorphic to a member of $\HH$.
The instance $(G,k,\Z_0)$ of \textsc{$d$-Constrained $\G$ Vertex Deletion}
is equivalent to $(G,k)$.

\item
Apply Theorem~\ref{thm:hitting-set} to $(\Z_0,k)$ to obtain a subfamily
$\Z \subseteq \Z_0$ of size $O(k^d)$.
The resulting instance $(G,k,\Z)$ is equivalent to $(G,k,\Z_0)$.

\item
Apply a kernelization algorithm for \textsc{$d$-Constrained $\G$ Vertex Deletion}
to $(G,k,\Z)$ to obtain an equivalent instance $(G',k',\Z')$.
\item\label{step:output-reduction}
Apply Lemma~\ref{lem:reduction} to $(G',k',\Z')$ and return the resulting
instance $(G^*,k^*)$ of \textsc{$\rclass{\G}{\HH}$ Vertex Deletion}.
\end{enumerate}

\begin{lemma}
The output instance $(G^*,k^*)$ returned by the algorithm above is equivalent
to the input instance $(G,k)$.
\end{lemma}
\begin{proof}
The first two steps are identical to those in Section~\ref{sec:black-box},
so $(G,k,\Z)$ is equivalent to $(G,k)$.
The third step preserves equivalence by the correctness of the constrained
kernel, and the fourth by Lemma~\ref{lem:reduction}.
\end{proof}

\subsection{A kernel for
\texorpdfstring{$d$}{d}-Constrained \texorpdfstring{$\G$}{G} Vertex Deletion}
\label{sec:adapting}
In this section, we describe how to adapt a kernel for
\textsc{$\G$ Vertex Deletion} to obtain a kernel for
\textsc{$d$-Constrained $\G$ Vertex Deletion}.
The reduction rules of a kernel for \textsc{$\G$ Vertex Deletion} may act on
instances with \emph{annotations}.
Let $P$ be a predicate on triples $(G,A,S)$, where $G$ is a graph,
$A$ is a set of annotations on $G$, and $S \subseteq V(G)$.
The annotations record auxiliary information about $G$, and the predicate $P$
specifies how this information constrains the deletion set $S$.
For example, $A$ may be a set of edges of $G$, with $P(G,A,S)$ requiring
$S$ to contain at least one endpoint of every edge in $A$.
Assume that $P$ is \emph{upward closed} in $S$, meaning that $P(G,A,S)$
implies $P(G,A,S')$ whenever $S \subseteq S' \subseteq V(G)$.
For each fixed integer $d \geq 2$, let $\Pi$ and $\Pi_d$ denote the following
two problems, respectively.
\problem{Annotated $\G$ Vertex Deletion}
{An undirected graph $G$, a nonnegative integer $k$, and a set $A$ of
annotations on $G$.}
{Is there a set $S \subseteq V(G)$ such that $|S| \leq k$, $G-S \in \G$,
and $P(G,A,S)$ holds?}

\problem{$d$-Constrained Annotated $\G$ Vertex Deletion}
{A tuple $(G,k,A,\Z)$, where $\I = (G,k,A)$ is an instance of $\Pi$ and
$\Z$ is a family of subsets of $V(G)$ such that $2 \leq |X| \leq d$
for every $X \in \Z$.}
{Is there a set $S$ that is both a solution of $\I$ and a hitting set for $\Z$?}

For an instance $\I = (G,k,A)$ of $\Pi$ and a family $\Z$ as above, we write
$\I_{\Z} = (G,k,A,\Z)$.

For an instance $\I$ of a problem, let $\sol{\I}$ be its
set of solutions and $\minsol{\I}$ its set of inclusion-minimal solutions.
A \emph{full solution mapping} from $\I$ to $\I'$ is a function
$f \colon \sol{\I} \to \sol{\I'}$.
A \emph{minimal solution mapping} from $\I$ to $\I'$ is a function
$f \colon \minsol{\I} \to \sol{\I'}$.
We use \emph{solution mapping} for either kind of function.

Reduction rules for $\Pi$ often fall into four types.
\begin{description}
\item[Type 1 (rejecting terminal rules)]
Rules that return a fixed no-instance.

\item[Type 2 (accepting terminal rules)]
Rules that return a fixed yes-instance.

\item[Type 3 (forced vertex deletion)]
Rules that identify a vertex $v$ that belongs to every solution.
Such a rule deletes $v$ from the graph and decreases the parameter by one.

\item[Type 4]
Nonterminal rules whose safeness proofs give solution mappings in both
directions between the input instance $\I$ and the output instance $\I'$.
\end{description}

Let $R$ be a safe type~1 rule for $\Pi$.
The adapted rule $R'$ applies to $\I_{\Z}$ exactly when $R$ applies to $\I$.
When applied, $R'$ returns a fixed no-instance of $\Pi_d$.
\begin{lemma}\label{lem:type-1-safe}
The rule $R'$ is safe for $\Pi_d$.
\end{lemma}
\begin{proof}
Let $\I_{\Z}$ be an instance of $\Pi_d$ to which $R'$ applies.
Since $R$ is safe, $\I$ is a no-instance of $\Pi$.
Every solution of $\I_{\Z}$ would also solve $\I$, so $\I_{\Z}$ is a no-instance.
Therefore, $R'$ is safe.
\end{proof}

For $\Pi_d$, we also use a type~1 rule that returns a fixed no-instance
when $k = 0$ and $\Z \neq \emptyset$.
In this case, the only set within budget is the empty set, which hits no
member of $\Z$.

Type~2 rules require separate justification since a yes-instance of $\Pi$
may have no solution that hits every set in $\Z$.

Let $R$ be a safe type~3 rule for $\Pi$.
The adapted rule $R'$ applies to $\I_{\Z}$ exactly when $R$ applies to $\I$.
When applied, $R'$ applies $R$ to $\I$ and removes from $\Z$ every set
containing the forced vertex $v$ deleted by $R$.
\begin{lemma}\label{lem:type-3-safe}
Suppose that whenever applying $R$ to $(G,k,A)$ yields $(G - \{v\},k-1,A')$,
we have
\[
P(G - \{v\},A',S) \iff P(G,A,S \cup \{v\})
\]
for every $S \subseteq V(G) \setminus \{v\}$ with $|S| \leq k-1$.
Then $R'$ is safe for $\Pi_d$.
\end{lemma}
\begin{proof}
Write $\I = (G,k,A)$, $\I' = (G - \{v\},k-1,A')$, and
$\Z' = \{X \in \Z \colon v \notin X\}$.
For every $S \subseteq V(G) \setminus \{v\}$ of size at most $k-1$,
deleting $S$ from $G - \{v\}$ gives $G - (S \cup \{v\})$.
Thus, by the hypothesis on $A'$, $S$ solves $\I'$ if and only if
$S \cup \{v\}$ solves $\I$.
Moreover, $S$ hits $\Z'$ if and only if $S \cup \{v\}$ hits $\Z$.
Since every solution of $\I_{\Z}$ contains $v$, $f(S) = S \setminus \{v\}$
is a full solution mapping from $\I_{\Z}$ to $\I'_{\Z'}$.
By the same equivalences, $f'(S) = S \cup \{v\}$ is a full solution mapping
from $\I'_{\Z'}$ to $\I_{\Z}$.
Thus, $R'$ is safe.
\end{proof}

We use the following lemmas for type~4 rules.

\begin{lemma}\label{lem:f1}
Let $\I$ and $\I'$ be instances of $\Pi$.
Let $\Z$ be a family of vertex sets such that $2 \leq |X| \leq d$
for every $X \in \Z$ and
$Z = \bigcup \Z$ is contained in the vertex sets of both graphs.
Let $f \colon \sol{\I} \to \sol{\I'}$ be a full solution mapping.
If $S \cap Z = f(S) \cap Z$ for every $S \in \sol{\I}$, then the restriction
of $f$ to $\sol{\I_{\Z}}$ is a full solution mapping from $\I_{\Z}$ to
$\I'_{\Z}$.
\end{lemma}
\begin{proof}
Let $S \in \sol{\I_{\Z}}$.
Since $S \in \sol{\I}$, we have $f(S) \in \sol{\I'}$.
Every member of $\Z$ is contained in $Z$, and $S \cap Z = f(S) \cap Z$.
Thus, $f(S)$ hits every member of $\Z$ and belongs to $\sol{\I'_{\Z}}$,
as required.
\end{proof}

\begin{lemma}\label{lem:f2}
Let $\I$ and $\I'$ be instances of $\Pi$ with the same parameter $k$.
Let $\Z$ be a family of vertex sets such that $2 \leq |X| \leq d$
for every $X \in \Z$ and
$Z = \bigcup \Z$ is contained in the vertex sets of both graphs.
Let $f \colon \minsol{\I} \to \sol{\I'}$ be a minimal solution mapping.
If $S \cap Z = f(S) \cap Z$ and $|f(S)| \leq |S|$ for every
$S \in \minsol{\I}$, then there is a full solution mapping from $\I_{\Z}$
to $\I'_{\Z}$.
\end{lemma}
\begin{proof}
We define a full solution mapping
$f^* \colon \sol{\I_{\Z}} \to \sol{\I'_{\Z}}$.
For each $S \in \sol{\I_{\Z}}$, choose an inclusion-minimal solution
$S_0 \subseteq S$ of $\I$.
Define $f^*(S) = f(S_0) \cup (S \cap Z)$.
By the hypothesis on $f$, we have $S_0 \cap Z = f(S_0) \cap Z$, so
\[
|f^*(S)| = |f(S_0)| + |(S \cap Z) \setminus f(S_0)|
= |f(S_0)| + |(S \setminus S_0) \cap Z|
\leq |S_0| + |(S \setminus S_0) \cap Z|
\leq |S| \leq k.
\]
Since $f(S_0)$ solves $\I'$ and $f(S_0) \subseteq f^*(S)$, heredity of $\G$
and upward closure of $P$ imply that $f^*(S)$ also solves $\I'$.
Since $S$ hits every set in $\Z$ and $S \cap Z \subseteq f^*(S)$,
so does $f^*(S)$.
Therefore, $f^*(S) \in \sol{\I'_{\Z}}$.
This proves that $f^*$ is a full solution mapping from $\I_{\Z}$ to $\I'_{\Z}$.
\end{proof}

\begin{corollary}\label{cor:type-4-safe}
Let $R$ be a safe type~4 rule for $\Pi$, and let $R'$ be a proposed
adaptation of $R$ to $\Pi_d$.
Suppose that whenever $R'$ transforms $\I_{\Z}$ into $\I'_{\Z'}$, the
following conditions hold.
\begin{enumerate}
\item\label{enu:Iprime}
$\I'$ can be obtained by a valid application of $R$ to $\I$.
\item\label{enu:Zprime}
$\Z' = \Z$ and the parameter in $\I'$ is the same as the parameter in $\I$.
\item\label{enu:SZ}
Let $Z = \bigcup \Z$.
The solution mappings $f$ and $f'$ from the safeness proof of $R$ satisfy
$S \cap Z = f(S) \cap Z$ and $|f(S)| \leq |S|$ for every $S$ in the domain of $f$,
and $S' \cap Z = f'(S') \cap Z$ and $|f'(S')| \leq |S'|$ for every $S'$
in the domain of $f'$.
\end{enumerate}
Then $R'$ is safe for $\Pi_d$.
\end{corollary}
\begin{proof}
By Lemmas~\ref{lem:f1} and~\ref{lem:f2}, there are full solution mappings in
both directions between $\I_{\Z}$ and $\I'_{\Z'}$.
Thus, $R'$ is safe.
\end{proof}

We define two subtypes of type~4 rules.
A \emph{type~4a} rule preserves all vertices and the parameter $k$, and its
safeness proof uses the identity mapping in both directions.
A \emph{type~4b} rule deletes one vertex $v$ and preserves $k$.
Its safeness proof uses the mappings $f(S) = S \setminus \{v\}$ and $f'(S') = S'$.

Let $R$ be a safe rule of type~4a or~4b for $\Pi$.
If $R$ is of type~4a, the adapted rule $R'$ applies to $\I_{\Z}$ exactly when
$R$ applies to $\I$.
If $R$ is of type~4b, $R'$ applies to $\I_{\Z}$ exactly when $R$ applies to
$\I$ and the vertex $v$ to be deleted can be chosen so that $v \notin \bigcup \Z$.
In both cases, $R'$ carries out such an application of $R$ on $\I$ and leaves
$\Z$ unchanged.
Every member of $\Z$ is therefore a subset of the remaining vertex set, so
the output is a valid instance of $\Pi_d$.
The rule $R'$ is safe by Corollary~\ref{cor:type-4-safe}.

\section{A kernel for
\texorpdfstring{$d$}{d}-Constrained Chordal Vertex Deletion}
\label{sec:chordal}

For each fixed $d \geq 2$, we adapt the \textsc{Chordal Vertex Deletion}
kernel of \citet{agrawal2019feedback} to obtain a kernel for
\textsc{$d$-Constrained Chordal Vertex Deletion}.
We use their numbering of the reduction rules.

A \emph{modulator} of a graph $G$ is a set $D \subseteq V(G)$ such that
$G-D$ is chordal.
A \emph{redundant modulator} is a modulator $D$ such that $D \setminus \{v\}$
is also a modulator for every $v \in D$.

In \textsc{Annotated Chordal Vertex Deletion}, the annotations are edges of
the current graph, called \emph{mandatory edges}.
Let $\EM$ be the set of mandatory edges.
The upward-closed predicate $P(G,\EM,S)$ holds exactly when $S$ contains
at least one endpoint of every mandatory edge.
The original algorithm also marks some edges as irrelevant.
These marks guide the application of the rules and impose no additional
condition on $S$.
The original kernel for \textsc{Chordal Vertex Deletion} has four stages.
\begin{enumerate}
\item
Construct a modulator $\tilde{D}$ and a redundant modulator $D$ for $G$.
\item
View the input $(G,k)$ as an instance $(G,k,\emptyset)$ of
\textsc{Annotated Chordal Vertex Deletion}.
\item
Apply reduction rules to obtain an instance $(G',k',\EM)$
of \textsc{Annotated Chordal Vertex Deletion} that is equivalent
to $(G,k,\emptyset)$.
\item
Apply a reduction rule (Rule~7) to $(G',k',\EM)$ to obtain an equivalent instance
$(G^*,k^*,\emptyset)$.
Return $(G^*,k^*)$ as an instance of \textsc{Chordal Vertex Deletion}.
\end{enumerate}

Unless a terminal rule applies, the first stage yields a modulator $\tilde{D}$ of size
at most $f(k)$, where $f(k) = O(k^3 \log^2 k)$.
It also yields a redundant modulator $D$ of size $O(k f(k))$.
The kernel maintains $D' = D \cup \tilde{D} \cup \bigcup \EM$.

At the end of the third stage, every clique in $G'-\tilde{D}$ has at most
$\kappa = O(k f(k)^2 (f(k)+k^3))$ vertices
\citep[Section~3.7]{agrawal2019feedback}.
The kernel covers a clique forest of $G'-D'$ with $O(|D'| k f(k))$ paths.
On each path, $O(|D'|)$ selected bags split the path into subpaths.
Each selected bag contains $O(\kappa)$ vertices, as does the union of the
bags on each remaining subpath.
Thus, $G'$ has $O(|D'| + |D'|^2 k f(k) \kappa)$ vertices.
Since $|\EM| \leq k^2$, we have $|D'| = O(k f(k))$, and Rule~7 adds
only $O(k^3)$ vertices.
It follows that the output graph satisfies
\[
|V(G^*)| = O(k^4 f(k)^5 (f(k)+k^3)) = O(k^{22} \log^{12} k).
\]

\subsection{The adapted kernel}
Given $(G,k,\Z)$, first apply Theorem~\ref{thm:hitting-set} to $(\Z,k)$.
Write $\Z$ for the resulting family and $Z = \bigcup \Z$.
Since $d$ is fixed, both $|\Z|$ and $|Z|$ are $O(k^d)$.
We set $D' = D \cup \tilde{D} \cup \bigcup \EM \cup Z$ and update $Z$ and
$D'$ whenever the corresponding families change.
The enlarged set $D'$ is still a redundant modulator since it contains $D$.
We use the zero-budget rule from Section~\ref{sec:adapting} and adapt the
original reduction rules as described there.
By Lemma~\ref{lem:type-1-safe}, the adapted kernel returns a fixed constrained
no-instance whenever a type~1 rule of the original kernel applies.
Each type~3 rule of the original kernel deletes a forced vertex $v$ and
removes the mandatory edges incident with $v$.
The adapted rule also removes from $\Z$ every set containing $v$.
Since $v$ hits precisely the mandatory edges removed by the original rule,
Lemma~\ref{lem:type-3-safe} implies that the adapted rule is safe.

The original kernel has two type~2 rules.
The first rule returns a fixed yes-instance when $k = 0$, $G$ is chordal,
and $\EM = \emptyset$.
The adapted rule additionally requires $\Z = \emptyset$ and returns a fixed
constrained yes-instance when it applies.
During initialization, if $k \log k \leq \log n$, where $n = |V(G)|$,
an exact algorithm for \textsc{Chordal Vertex Deletion} solves $(G,k)$
in polynomial time.
If the exact algorithm accepts, the second type~2 rule returns a fixed
yes-instance.
The solution found by the exact algorithm need not hit every set in $\Z$.
The adapted kernel therefore uses this solution as the modulator
$\tilde{D}$ and continues processing the instance.

We now consider the type~4 rules of the original kernel.
Rules~1, 3, 4(a), and~4(b) are of type~4a.
The two type~4b rules are Rule~5 and the vertex deletion in Lemma~4.12
of \citet{agrawal2019feedback}.
As in Section~\ref{sec:adapting}, the adapted kernel applies each rule of
type~4a or~4b to the underlying instance and leaves $\Z$ unchanged.
For a type~4b rule that deletes $v$, it also requires $v \notin Z$.

Rules~6 and~7 are the only type~4 rules of the original kernel outside
these two subtypes.
For Rule~6, the adapted kernel applies the original rule to
$\I = (G,k,\EM)$ and leaves $\Z$ unchanged.
An application of Rule~6 to $\I$ defines
a set $U \subseteq V(G) \setminus D'$ and a subset $M \subseteq U$.
The rule selects a vertex $u \in U \setminus M$, deletes $u$, and adds edges
to make $N_G(u)$ a clique.
The rule preserves $k$.
Since $Z \subseteq D'$ and $u \in U$, the deleted vertex lies outside $Z$,
so the resulting instance $\I'_{\Z}$ is well defined.
In their proof of safeness, \citet[Lemmas~3.35 and~3.36]{agrawal2019feedback}
define the mappings $f$ and $f'$ for minimum-size solutions.
However, their forward argument applies to every inclusion-minimal solution
of $\I$, and their reverse argument applies to every solution of $\I'$.
Let $S$ be an inclusion-minimal solution of $\I$.
If $u \notin S$, then $f(S) = S$.
Otherwise, $f(S) = (S \setminus T) \cup R$ for sets $T \subseteq S \cap U$
and $R \subseteq U$ with $|R| \leq |T|$.
Thus, $|f(S)| \leq |S|$ in both cases.
Additionally, since $U \cap D' = \emptyset$ and $Z \subseteq D'$,
we have $S \cap Z = f(S) \cap Z$.
The reverse mapping $f'$ is the identity mapping.
Thus, both mappings satisfy condition~\ref{enu:SZ}, and the adapted rule is
safe by Corollary~\ref{cor:type-4-safe}.

In place of Rule~7, we use Rule~$7'$, which transfers the mandatory edges
to $\Z$ as two-element sets and clears $\EM$.
Since $d \geq 2$, these are valid constraints.
The graph, budget, and family of sets to be hit are unchanged, so the rule
is safe.

\subsection{The size of the reduced instance}

Let $G$ be the graph at the end of the third stage of the adapted kernel.
Every clique in $G-(\tilde{D} \cup Z)$ has at most $\kappa$ vertices.
Otherwise, extend a larger clique to a maximal clique $K$ of $G-\tilde{D}$.
The procedure of \citet[Lemma~4.12]{agrawal2019feedback} either finds a
forced vertex or a new mandatory edge, or marks at most $\kappa$ vertices
of $K$.
In the last case, some unmarked vertex of $K$ lies outside $Z$ and can
still be deleted.
In all cases, a reduction would still apply.
Since $D'$ contains $\tilde{D} \cup Z$, every bag of the clique forest
of $G-D'$ has size at most $\kappa$.
For the enlarged redundant modulator $D'$, every vertex eligible for
deletion by Rule~5 lies outside $D'$ and hence outside $Z$.
The bound on the number of paths in
\citet[Observation~1]{agrawal2019feedback} therefore still applies.
Thus, $G$ has $O(|D'| + |D'|^2 k^2 f(k)^3 (f(k)+k^3))$ vertices.
Here $|D'| = O(k f(k)+|Z|)$.
Since $|Z| = O(k^d)$, the adapted bound is polynomial in $k$.

To obtain a smaller kernel, \citet{agrawal2019feedback} run the algorithm twice.
The first pass returns an equivalent instance $(G',k')$ with
$|V(G')| = k^{O(1)}$ and $k' \leq k$.
Write $n' = |V(G')|$.
The approximation algorithm gives a modulator of size $O(k' \log^2 n')$
on every yes-instance.
If its size exceeds the guaranteed bound, we can reject the instance.
Since $n'$ is polynomial in $k$, the second pass can use the bound
$f'(k) = O(k \log^2 k)$ on the modulator size.
This gives an equivalent instance $(G^*,k^*)$ with $O(k^{12} \log^{10} k)$ vertices.

For \textsc{$d$-Constrained Chordal Vertex Deletion}, we likewise run two
passes, starting with $(G,k,\Z)$.
The constrained instance returned by Rule~$7'$ in the first pass is the input
to the second pass.
Since its number of vertices is polynomial in $k$, the second pass can use
the same modulator bound $f'(k)$.
Let $(G',k',\Z')$ be the output of the second pass, and write
$N = |V(G')|$ and $M = |E(G')|$.
For the bounds below, take the constraint family $\Z$ and the set $D'$ at
the end of the third stage of the second pass, and write $Z = \bigcup \Z$.
When Rule~$7'$ applies, at most $k^2$ mandatory edges remain
\citep[Lemma~3.4]{agrawal2019feedback}.
The two passes therefore add at most $2k^2$ pairs to the constraint family
in total.
Since $d \geq 2$, the initial $O(k^d)$ sets and the transferred pairs
together contain $O(k^d)$ distinct vertices.
Thus, both $|\Z'|$ and $|Z|$ are $O(k^d)$.
For the rest of the analysis, assume that $d \geq 3$.
Then $k^2 \log^2 k = O(k^d)$, so the third-stage bound gives
\[
\begin{aligned}
N & = O((k f'(k) + |Z|)^2 k^2 f'(k)^3 (f'(k) + k^3)) \\
  & = O((k^2 \log^2 k + |Z|)^2 k^8 \log^6 k)
    = O(k^{2d+8} \log^6 k).
\end{aligned}
\]

We next bound $M$.
Substituting $f'(k)$ in the clique bound gives
$\kappa = O(k^6 \log^4 k)$ for the cliques in $G'-(\tilde{D} \cup Z)$.
Since $\tilde{D}$ is a modulator and $D'$ contains $\tilde{D} \cup Z$,
$G'-D'$ is chordal and each of its cliques has at most $\kappa$ vertices.
By Corollary~\ref{cor:chordal-edges},
$|E(G'-D')| \leq (\kappa-1) |V(G'-D')| \leq N \kappa$.
At most $N |D'|$ edges have an endpoint in $D'$.
Since $|D'| = O(k f'(k)+|Z|) = O(k^d)$, we obtain
$M \leq N (\kappa + |D'|) = O(N (k^6 \log^4 k + k^d))$.

\begin{theorem}\label{thm:main}
Let $\HH$ be a fixed nonempty finite family of graphs on at most $d$ vertices each,
where $d \geq 3$.
Then \textsc{$\rclass{\Gchordal}{\HH}$ Vertex Deletion} has a kernel with
$O(k^{2d+8} \log^8 k \cdot (k^6 \log^4 k + k^d))$ vertices.
\end{theorem}
\begin{proof}
If $\rclass{\Gchordal}{\HH}$ is finite, its graphs have bounded order.
We can decide the problem in polynomial time by enumerating induced subgraphs
of bounded order and checking whether one belongs to the class and has at
least $|V(G)|-k$ vertices.
This gives a constant-size kernel.
Otherwise, the class is nontrivial, since it excludes every hole.
Given an instance $(G,k)$, apply the four steps in Section~\ref{sec:general}.
In the third step, use the two-pass kernel described above.
Chordal graphs can be recognized in linear time \citep{tarjan1984simple}.
Applying Lemma~\ref{lem:reduction} to the second-pass output $(G',k',\Z')$
and using $|\Z'| = O(k^d)$ and $\log N = O(\log k)$ gives
\[
|V(G^*)| = O((N+M+|\Z'|) \log^2 N)
= O(k^{2d+8} \log^8 k \cdot (k^6 \log^4 k + k^d)).\qedhere
\]
\end{proof}

Table~\ref{tab:adapted} gives the improved kernel bounds obtained by
applying Theorem~\ref{thm:main} to the first three classes in
Table~\ref{tab:black-box}.

\begin{table}[htbp]
\centering
\small
\setlength{\belowcaptionskip}{5pt}
\caption{Kernels for \textsc{$\G'$ Vertex Deletion} from
Theorem~\ref{thm:main}, where $\G' = \rclass{\Gchordal}{\HH}$.
We omit $O(\cdot)$ and write $L = \log k$.
For fixed $p \geq 2$ and $q \geq 1$, we set $s = (p+1)(q+1)$.}
\label{tab:adapted}
\setlength{\tabcolsep}{3pt}
\renewcommand{\arraystretch}{1.08}
\begin{tabular*}{\linewidth}{@{\extracolsep{\fill}}llcc@{}}
\toprule
Class $\G'$ & $\HH$ & $d$ & Vertices \\
\midrule
4-leaf powers & $\HH^*$ & $9$ & $k^{35} L^8$ \\
\addlinespace
Chordal $(p,q)$-graphs & $\{(q+1)K_{p+1}\}$ & $s$
  & $\begin{array}{@{}ll@{}}
     k^{26} L^{12} & \text{if } s = 6 \\
     k^{3s+8} L^8 & \text{if } s > 6
     \end{array}$ \\
\addlinespace
Strictly chordal graphs & $\{\text{dart},\text{gem}\}$ & $5$ & $k^{24} L^{12}$ \\
\bottomrule
\end{tabular*}
\end{table}

\section*{Declaration of generative AI use}

The author obtained the results in this paper with assistance from ChatGPT.
The author verified all the results.
The author wrote the first draft of the manuscript and used ChatGPT
to assist with subsequent revisions.
The author takes full responsibility for the final manuscript.

\end{document}